\documentclass[twocolumn,aps,prb,10pt,superscriptaddress]{revtex4-2}

\usepackage{graphicx}
\usepackage[dvipsnames]{xcolor}
\definecolor{bdiv1-00}{HTML}{fcdc64}
\definecolor{bdiv1-01}{HTML}{f8955f}
\definecolor{bdiv1-02}{HTML}{d3583f}
\definecolor{bdiv1-03}{HTML}{9f2720}
\definecolor{bdiv1-04}{HTML}{541511}
\definecolor{bdiv1-05}{HTML}{020102}
\definecolor{bdiv1-06}{HTML}{332346}
\definecolor{bdiv1-07}{HTML}{634487}
\definecolor{bdiv1-08}{HTML}{7375be}
\definecolor{bdiv1-09}{HTML}{7bacef}
\definecolor{bdiv1-10}{HTML}{77edca}

\usepackage[
colorlinks=true,
linkcolor=bdiv1-07,
citecolor=bdiv1-07,
urlcolor=bdiv1-07,
]{hyperref}

\usepackage{stix}
\usepackage{xspace}
\usepackage{amsmath}
\usepackage{amsfonts}
\usepackage{amssymb}
\usepackage{mathtools}
\usepackage{physics}
\usepackage{comment}
\usepackage[capitalize]{cleveref}
\usepackage{sidecap}
\usepackage{chemformula}
\usepackage{enumitem}
\usepackage[anchor=SM]{suppcites}

\usepackage{makerobust}

\newif\ifsuppactive
\makeatletter
\newif\ifsupp@used
\DeclareRobustCommand\suppname{%
\ifsuppactive%
  Section%
\else%
  \ifsupp@used%
    SM~\cite{SM}%
  \else%
    Supplemental Material (SM~\cite{SM})%
    \global\supp@usedtrue%
  \fi%
\fi%
}
\DeclareRobustCommand\suppnames{%
\ifsuppactive%
  Sections%
\else%
  \ifsupp@used%
    SMs~\cite{SM}%
  \else%
    Supplemental Materials (SMs~\cite{SM})%
    \global\supp@usedtrue%
  \fi%
\fi%
}
\DeclareRobustCommand\suppfig{%
\ifsuppactive%
  Fig.%
\else%
  \ifsupp@used%
    SM~\cite{SM}%
  \else%
    Supplemental Material (SM~\cite{SM})%
    \global\supp@usedtrue%
  \fi%
\fi%
}
\DeclareRobustCommand\suppfigs{%
\ifsuppactive%
  Figs.%
\else%
  \ifsupp@used%
    SMs~\cite{SM}%
  \else%
    Supplemental Materials (SMs~\cite{SM})%
    \global\supp@usedtrue%
  \fi%
\fi%
}
\DeclareRobustCommand\Suppfig{%
\ifsuppactive%
  Figure%
\else%
  \ifsupp@used%
    SM~\cite{SM}%
  \else%
    Supplemental Material (SM~\cite{SM})%
    \global\supp@usedtrue%
  \fi%
\fi%
}
\DeclareRobustCommand\Suppfigs{%
\ifsuppactive%
  Figures%
\else%
  \ifsupp@used%
    SMs~\cite{SM}%
  \else%
    Supplemental Materials (SMs~\cite{SM})%
    \global\supp@usedtrue%
  \fi%
\fi%
}
\makeatother
\crefname{suppsection}{\suppname}{\suppnames}
\Crefname{suppsection}{\suppname}{\suppnames}
\crefname{suppfigure}{\suppfig}{\suppfigs}
\Crefname{suppfigure}{\Suppfig}{\Suppfigs}
\newcommand{\supplement}[1]{%
  \suppactivetrue
  \onecolumngrid
  \clearpage%
  \title{#1}%
  \maketitle%
  \setcounter{equation}{0}%
  \setcounter{figure}{0}%
  \setcounter{table}{0}%
  \setcounter{page}{1}%
  \makeatletter%
  \renewcommand{\thesection}{S\arabic{section}}%
  \renewcommand{\thesubsection}{\Alph{subsection}}%
  \renewcommand{\theequation}{S\arabic{equation}}%
  \renewcommand{\thefigure}{S\arabic{figure}}%
  \renewcommand{\thetable}{S\Roman{table}}%
  \renewcommand{\thepage}{S\arabic{page}}%
  \numberwithin{figure}{section}%
  \numberwithin{table}{section}%
  \numberwithin{equation}{section}%
  \crefalias{section}{suppsection}%
  \crefalias{subsection}{suppsection}%
  \crefalias{figure}{suppfigure}%
  \makeatother%
  \onecolumngrid%
}
\makeatletter
\def\maketitle{
\@author@finish
\title@column\titleblock@produce
\suppressfloats[t]}
\makeatother

\let\oldcite\cite
\renewcommand{\cite}[1]{\if\relax\detokenize{#1}\relax\textbf{\color{red}[?]}\else\oldcite{#1}\fi}

\usepackage{iftex}
\ifluatex
\usepackage{lua-ul}

\else
\usepackage[normalem]{ulem}
\fi

\newcommand{\prlparagraph}[1]{\textit{#1}---}
\newcommand{\vdagger}{\vphantom{\dagger}}
\newcommand{\bv}[1]{\boldsymbol{#1}}

\newcommand\eulerParam[2]{\item\texttt{#1 = #2;}}

\def\paperAuthors{%
    \author{Jun Wei Tan}
    \thanks{These authors contributed equally}
    \affiliation{Institut für Theoretische Physik und Astrophysik and Würzburg-Dresden Cluster of Excellence ctd.qmat, Universität Würzburg, 97074 Würzburg, Germany}
    \affiliation{Department of Physics, National University of Singapore, Singapore 117551, Republic of Singapore}
    \author{C.~Alexander~Baum}
    \thanks{These authors contributed equally}
    \affiliation{Institut für Theoretische Physik und Astrophysik and Würzburg-Dresden Cluster of Excellence ctd.qmat, Universität Würzburg, 97074 Würzburg, Germany}
    \author{Ching Hua Lee}
    \affiliation{Department of Physics, National University of Singapore, Singapore 117551, Republic of Singapore}
    \author{Ronny~Thomale}
    \affiliation{Institut für Theoretische Physik und Astrophysik and Würzburg-Dresden Cluster of Excellence ctd.qmat, Universität Würzburg, 97074 Würzburg, Germany}
    \author{Lennart~Klebl}
    \email{lennart.klebl@uni-wuerzburg.de}
    \affiliation{Institut für Theoretische Physik und Astrophysik and Würzburg-Dresden Cluster of Excellence ctd.qmat, Universität Würzburg, 97074 Würzburg, Germany}
    }
\def\paperTitle{%
  Microscopic Origin of Loop Currents in the Kagome Hubbard Model
}

\begin{document}

\title{\paperTitle}
\paperAuthors

\date{\today}

\begin{abstract}
  Kagome metals host a cascade of intertwined orders, in which time-reversal
  symmetry breaking, widely attributed to loop currents, accompanies a charge
  density wave. We show that charge order and loop currents share a common
  electronic origin: short-ranged antiferromagnetic spin fluctuations.
  Since the same fluctuations favor charge order, loop currents emerge as
  its descendant, robust against long-ranged Coulomb repulsion, doping, and
  electron--phonon coupling.
\end{abstract}

\maketitle

\prlparagraph{Introduction}%
Kagome metals have emerged as a platform for studying intertwined correlated orders~\cite{ortiz2019new, ortiz2020csv3sb5, neupert2022charge, jiang2023Kagome, wilson2024av3sb5, disante2026Kagome, arachchige2022charge, li2023electronic}.
In the vanadium-based 135 compounds (\ch{AV3Sb5}) in particular, an unprecedented cascade of orders unfolds within the charge channel: a $2\times2$ charge density wave (CDW) is followed by time-reversal and rotation symmetry breaking at lower temperatures, before superconductivity sets in~\cite{wilson2024av3sb5}---reminiscent of, yet richer than, the intertwined orders of the cuprates~\cite{fradkin2015intertwined}.
Loop currents are believed to be responsible for the time-reversal symmetry breaking (TRSB) that accompanies the charge order~\cite{fernandes2026loopcurrent}.
The interplay of CDW formation and TRSB is delicate, and experimental results on the onset of TRSB seem contradictory:
While most scanning tunneling microscopy (STM)~\cite{jiang2021unconventional, wang2021electronic}, muon spin rotation~\cite{mielke2022timereversala, khasanov2022timereversal, guguchia2023hidden, kataria2026evolving}, Kerr effect~\cite{xu2022threestate, wu2022simultaneous}, and chiral transport~\cite{guo2022switchable, guo2024correlated} measurements indicate that TRSB emerges below the CDW transition $T_\mathrm{CDW}$, other studies report the absence of chiral flux in STM~\cite{li2022no} and a null polar Kerr effect~\cite{saykin2023high}.
Strikingly, some experiments even claim TRSB above $T_\mathrm{CDW}$~\cite{li2022rotation, asaba2024evidence, suetsugu2026microscopic, cha2026evidence}; the debate has not yet settled~\cite{nikolov2026microscopic}.

This experimental complexity may well be rooted in the symmetry structure of loop current order (LCO) and CDW.
Classifying the extended point group of the $2\times 2$ translation symmetry-broken Kagome unit cell~\cite{venderbos2016symmetry}, one finds a cubic term in the Ginzburg--Landau (GL) free energy that couples the LCO and CDW order parameters~\cite{wagner2023phenomenology}.
This coupling leads to a rich phase structure that is phenomenologically consistent with, e.g., the experimental response to strain~\cite{guo2024correlated}; an analogous field-induced current-bond coupling has been predicted to drastically enhance LCO in a magnetic field~\cite{tazai2024drastic}.
A phenomenological GL treatment, however, cannot determine the causal relation between the two orders: does the CDW drive the LCO, or do both descend from a common microscopic origin?
Many microscopic mechanisms for LCO in \ch{AV3Sb5} have been proposed~\cite{feng2021chiral, feng2021lowenergy, denner2021analysis, lin2021complex, park2021electronic, christensen2022loop, scammell2023chiral, li2024intertwined, fu2025exotic, zhan2026loop, dong2023loopcurrent, ferrari2022charge}, with the prevailing picture being an attraction in the LCO channel mediated by bond-order fluctuations~\cite{tazai2023chargeloop}.
Away from Van Hove filling, in contrast, antiferromagnetic spin fluctuations have recently been shown~\cite{baum2026exotic} to be the key ingredient for the emergence of LCO~\cite{wen2010interactiondriven, zhu2016interactiondriven}.

\begin{figure}
    \centering
    \includegraphics{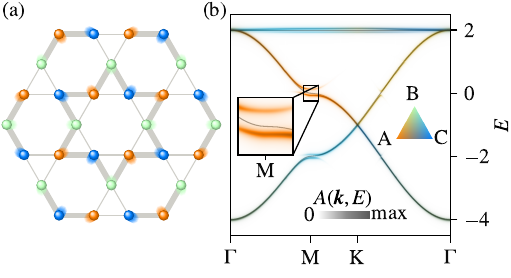}
    \caption{
    Kagome Hubbard model in the CBO background.
    (a): $2\times2$ Star-of-David CBO bond pattern with strong (thick) and weak (thin) bonds modulated as $t \pm \delta t$, along with the associated lattice distortion (smeared-out nuclei).
    (b): Spectral function $A(\bv k,E)=-(1/\pi)\,\mathrm{Im}\sum_o\langle\bv k,o|(E+i\eta-H)^{-1}|\bv k,o\rangle$ along the $1\times 1$ cell's irreducible path in the CBO phase, where $H$ is the Hamiltonian
    with the CBO, $|\bv k,o\rangle$ the Bloch state of sublattice $o$ of the pristine lattice,
    and $\eta=0.025\,t$.
    The color indicates the share of each sublattice.
    We show a zoom-in of the gap opening at the pure (p-type) VHS. The pristine Kagome bands are indicated as thin gray lines.
    }
    \label{fig:model}
\end{figure}

The geometric frustration of the Kagome lattice is imprinted on its band structure through the sublattice interference mechanism~\cite{kiesel2012sublattice}: the Van Hove points are completely (purely) sublattice polarized, cf.~\cref{fig:model}~(b), a feature that angle-resolved photoemission resolves directly at the Fermi level of \ch{CsV3Sb5}~\cite{kang2022twofold}.
Since local interactions cannot couple efficiently to the nesting vectors connecting such sublattice-pure Fermi surface patches, unconventional and nonlocal orders are abundant.
Unbiased many-body methods are therefore required to resolve the competing ordering tendencies; the functional renormalization group (FRG) in particular has emerged as a reliable tool to study the phase diagrams of various Kagome systems~\cite{wang2013competing, kiesel2013unconventional, profe2024kagome, schwemmer2024sublattice, bigi2025pomeranchuk, beck2026kekule}.
By treating magnetic, charge, and pairing fluctuations on equal footing, the FRG is well suited to disentangle which fluctuations drive which order.

In this Letter, we provide evidence for a common electronic origin of CDW order and LCO in Kagome metals. 
We perform FRG simulations around pure Van Hove filling of the Kagome Hubbard model, starting from a weakly translation symmetry-broken $2\times2$ cell, i.e., with the CDW as the parent state.
Our results show LCO as a robust secondary order of the CDW parent state, irrespective of the details of the Coulomb repulsion, the inclusion of electron--phonon coupling~\cite{yang2022functional, yang2024charge, baum2026electron}, or doping.
This sets our results apart from previous works that impose mean-field bias by selecting the LCO state~\cite{feng2021chiral, lin2021complex, dong2023loopcurrent, zhou2022chern, lin2025interplay, friedlan2026emergence, chakraborty2026orbital} or bond fluctuations that drive it~\cite{tazai2023chargeloop}; as well as from spinless models, where long range Coulomb repulsion directly drives the LCO~\cite{zhan2026loop}. Note that loop-current phases found in mean-field theory need not survive in unbiased treatments, as shown for interacting fermions on the honeycomb lattice~\cite{motruk2015interactiondriven, capponi2015phase, scherer2015correlated}.
In contrast to these proposals, we find short-range antiferromagnetic exchange $J$ to be decisive, extending the spin-fluctuation mechanism found away from Van Hove filling~\cite{baum2026exotic} to the CDW parent phase.
Similarly, spin exchange has recently been found to drive interlayer loop currents in bilayer models~\cite{zinni2026competing, fan2025timereversal}.
Notably, $J$ drives \emph{both} the CDW---in line with spin-fluctuation-driven bond order~\cite{tazai2022mechanism, profe2024kagome}---\emph{and} the LCO, but the particle-hole susceptibility generally favors the CDW, underlining the secondary role of the LCO.
Strengthening the CDW fluctuations by coupling the corresponding Su--Schrieffer--Heeger (SSH) phonons does \emph{not} enhance the LCO tendencies significantly. The system is instead pushed towards a rotation symmetry-broken $d$-wave Pomeranchuk instability.
In the CDW background, the resulting LCO opens a topological gap with Chern number $\mathcal C=\pm1$, giving rise to an anomalous Hall response whose net value in layered materials depends on the stacking of the current chiralities.

\prlparagraph{Model \& Method}%
We work with the single-orbital Kagome Hubbard model, whose Hamiltonian reads
\begin{multline}
        \mathcal{H}_\mathrm{el} =
        -t\sum_{\langle ij\rangle \sigma}
        \left( c_{i\sigma}^\dagger c_{j\sigma}^{\vdagger} + \mathrm{h.c.} \right)
        \\+ U\sum_{i}n_{i\uparrow}n_{i\downarrow} +V\sum_{\langle i,j\rangle \sigma\sigma'} n_{i\sigma^{\vphantom{\prime}}}n_{j\sigma'}\,,
\label{eq:el_model}
\end{multline}
with on-site Hubbard interaction $U$ and nearest neighbor interaction $V$. We fix the energy scale by setting the hopping to $t\equiv 1$.
Geometrically, the Kagome lattice consists of corner-sharing triangles with a three-sublattice unit cell.
The resulting band structure exhibits a flat band and two Van Hove singularities (VHS).
The upper VHS has pure (p-type) sublattice character at each given inequivalent M point, while the lower VHS has mixed (m-type) character distributed across the other two sublattices.
At p-type Van Hove filling, sublattice interference, i.e., nesting of Fermi surface regions with different sublattice character, suppresses on-site scattering and promotes nonlocal (bond) channels~\cite{kiesel2012sublattice, kiesel2013unconventional}.
This absence of a strongly preferred interaction channel leads to highly nontrivial interplay between magnetic, pairing and charge fluctuations and thus a rich phase diagram.

Previous FRG treatments have found an instability towards a $\bv q=\mathrm{M}$ charge bond order (CBO) for $U\sim 3|t|$, that is robust under perturbation by nonlocal interactions~\cite{profe2024kagome}.
Linear combination of the three M points suggests a $2\times 2$ reconstruction of the lattice towards the so-called (inverse) Star-of-David (SD/ISD) phase.
Several calculations have demonstrated that this phase is supported by both electronic~\cite{kiesel2013unconventional, wang2013competing, denner2021analysis, park2021electronic, profe2024kagome} and phononic~\cite{christensen2021theory, tan2021charge, yang2024charge, enzner2026phonon} mechanisms.
Experimentally, Kagome metals in the 135 family (\ch{AV3Sb5}) favor layered $2\times 2\times 2$ SD/ISD stacking~\cite{ortiz2021fermi, ratcliff2021coherent, kang2023charge, mcguinness_soft_2026} around $78$--$102\,\mathrm{K}$, which is consistent with the most unstable phonon modes from density functional perturbation theory (DFPT) calculations~\cite{enzner2026phonon}.
This suggests electron--phonon coupling as the primary mechanism for the onset of CBO/CDW; and electronic correlations playing an auxiliary role.

\Cref{fig:model} shows a real-space plot of the hopping pattern in the SD configuration~(a), as well as the spectral function of the Kagome Hubbard model in the SD phase~(b, backfolded to the $1\times 1$ cell).
While the onset of the CBO/CDW has been treated from both the electronic and phononic point of view, the microscopic nature of the experimentally observed TRSB state remains elusive.
Taking the phenomenological perspective of a Ginzburg Landau analysis hints at a connection between CBO and LCO order:
Consider the symmetry-allowed terms to the free energy up to cubic order,
\begin{multline}
F=\sum_i(\alpha|\Delta_i^{\vphantom{\prime}}|^2+\alpha'|\Delta'_i|^2)+\beta\,\Delta^{\vphantom{\prime}}_1\Delta^{\vphantom{\prime}}_2\Delta^{\vphantom{\prime}}_3 + {}\\
\gamma\,(\Delta^{\vphantom{\prime}}_1\Delta'_2\Delta'_3+\text{cycl.})+\dots\,,\label{eq:Ginzburg_Landau}
\end{multline}
where $\Delta^{\vphantom{\prime}}_i$ ($\Delta'_i$) describes the independent CBO (LCO) form factor components that transform as the $F^{\vphantom{\prime}}_1$ and $F_2'$ irreducible representations (irreps) of the extended point group $C_{6v}^{\prime\prime\prime}$~\cite{venderbos2016symmetry, wagner2023phenomenology}, respectively.
Crucially the cubic terms $\propto \beta, \gamma$ respectively select between SD/ISD configurations and act as a (possibly negative) mass of the LCO, once the CBO gap $\Delta_i$ is nonzero.
Phenomenologically, the latter describes the transition to LCO in the CBO background that is observed in experiment.
This treatment however is unable to resolve the precise mechanism for such a transition, as it blurs the lines between a common origin and a causal relationship of LCO and CBO order.

\begin{figure}
    \centering
    \includegraphics{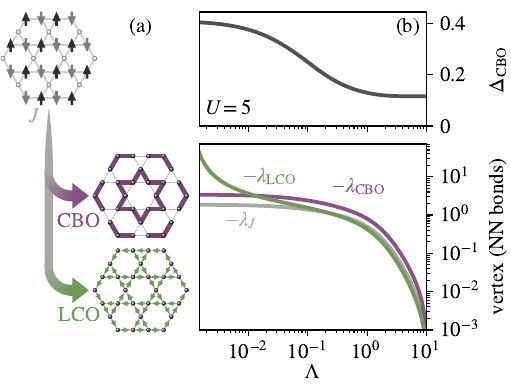}
    \caption{
    Effective spin exchange induces both CBO and LCO.
    (a)~Schematic showing spin correlations from nearest-neighbor exchange (here some $\bv q=M$ pattern), as well as CBO and LCO states.
    Along the FRG flow, the spin fluctuations cannot diverge because of frustration but seed bond and current orders in the charge sector.
    Due to higher support on the susceptibility CBO diverges first (top) but LCO fluctuations are large.
    (b)~The flow with self-consistent CBO gap $\Delta$ (top) and the $J$, CBO, and LCO vertex elements projected to the charge channel (bottom).
    As the CBO gap opens up, the related fluctuations are suppressed, allowing for a subsequent LCO instability.
    }
    \label{fig:flow_and_exchange}
\end{figure}

We untangle the relationship between CBO and LCO by employing the FRG~\cite{metzner2012functional, platt2013functional, dupuis2021nonperturbative, profe2024codebase, profe2024diverge}. It allows us to dynamically flow into the CBO phase and discover secondary instabilities in an unbiased manner.
At the start of the RG flow (in the ultraviolet), we equip the system with a weak CBO gap [cf.~\cref{fig:model}~(b)] and self-consistently track its evolution by including electronic self energies in the flow equations.
As the energy scale is lowered towards the infrared, the gap grows, in turn suppressing the divergence of the two-particle scattering elements related to the CBO phase, and leading to an asymptotically stable value of the gap, see \cref{fig:flow_and_exchange}~(a).
This allows for a study of subsequent ordering tendencies, such as LCO.
Within the (standard) approximations taken, the FRG flow indicates an ordered phase as divergence of the two-particle vertex at energy scale $\Lambda_c$, which roughly corresponds to a critical temperature of the transition.
The precise nature of this subsequent ordering is then characterized by the content of the two-particle vertex at the divergence.
Details on the FRG, self-consistent flow into the CBO, and the inclusion of electron--phonon coupling (EPC) can be found in \cref{app:frg-details,app:ssb-flow,app:epfrg}.

\prlparagraph{Results}%
Using self-consistent FRG inside the CBO phase, we robustly observe LCO (in the 
$F_2'$ irrep of $C_{6v}^{\prime\prime\prime}$) as the leading instability.
\Cref{fig:flow_and_exchange}~shows a schematic of the mechanism~(a) along with representative flow data for $U=5$~(b).
The flow from ultraviolet to infrared RG scales $\Lambda\sim T$ is described as follows:
Starting from a small SD-like gap $\Delta_0$, the flow at large scales $\Lambda \gg \Delta_0$ is dominated by a buildup in antiferromagnetic exchange coupling.
Due to geometric frustration, these latent antiferromagnetic tendencies stay short ranged, preventing magnetic order.
Through cross-feeding into the charge channel, this effective spin-exchange interaction seeds both bond- and current-like terms.
To make the seeding explicit, we define the bond bilinear operator $b_{ij\uparrow} = c^\dagger_{j\uparrow}c^{\vdagger}_{i\uparrow}$.
Up to single-particle terms, the antiferromagnetic nearest neighbor interaction in the exchange channel can be written as
\begin{equation}
    H_\mathrm{AFM} = J
    c^\dagger_{i\uparrow}
    c^{\vdagger}_{i\downarrow}
    c^\dagger_{j\downarrow}
    c^{\vdagger}_{j\uparrow}
    \hat{=} 
    -J
    c^\dagger_{i\uparrow}
    c^{\vdagger}_{j\uparrow}
    c^\dagger_{j\downarrow}
    c^{\vdagger}_{i\downarrow} = -J b_{ij\uparrow}^{\dagger}b_{ij\downarrow}^{\vdagger} \,.
    \label{eq:J_rewriting}
\end{equation}
The CBO and LCO are bond density/current operators, so we express them as
$\Delta = \sum_s \big(b_{ijs} + b_{jis}\big)$ and
$\Delta^\prime = i \sum_s \big( b_{ijs} - b_{jis} \big)$, respectively.
The corresponding projectors to CBO/LCO fluctuations in the space of two-particle vertices are obtained from the outer product $P^{(\prime)} = \Delta^{(\prime)\dagger}\Delta^{(\prime)\vdagger}$, which results in
\begin{align}
    \label{eq:projector_separation_1}
    P &{}= \sum_{st} \big( \underbrace{
    b_{ijs}^\dagger b_{ijt}^{\vdagger} +
    b_{jis}^\dagger b_{jit}^{\vdagger}
    }_{D_{ij}^{st}} +
    \underbrace{
    b_{ijs}^\dagger b_{jit}^{\vdagger} +
    b_{jis}^\dagger b_{ijt}^{\vdagger}
    }_{I_{ij}^{st}} \big) \,, \\
    \label{eq:projector_separation_2}
    P' &{}= \sum_{st} \big(D_{ij}^{st}-I_{ij}^{st}\big) \,.
\end{align}
We then observe that AFM fluctuations are equally attractive in the LCO and CBO channel, because $H_\mathrm{AFM} \propto D_{ij}^{\uparrow\downarrow}$ and $D \perp I$.
In the full FRG flow \cref{fig:flow_and_exchange}~(b), we show the nearest-neighbor spin component $J$ [cf.~\cref{eq:J_rewriting}], projected into the charge channel ($\lambda_J$); together with nearest-neighbor LCO/CBO vertex elements and the self-consistent CBO gap.
At energies down to $\Lambda\gtrsim 10^{-1}$ the LCO and $J$ components are almost exactly degenerate ($\lambda_\mathrm{LCO} \approx \lambda_J$), while contributions from the on-site part to the CBO leads to a small quantitative offset in $\lambda_\mathrm{CBO}$.
In contrast to the nearest-neighbor spin exchange $J$, the particle-hole susceptibility does not support CBO and LCO equally.
Like the two-particle interaction, cf.~\cref{eq:projector_separation_1,eq:projector_separation_2}, its projection on the CBO and LCO states may be separated into direct/interference terms $\chi^0 = D^\chi \pm I^\chi$, where the minus sign appears in the LCO case.
This generically results in a preference for CBO over LCO at intermediate scales~\cite{fu2025exotic}.
However, the nonzero CBO gap effectively caps the free CBO susceptibility $\chi^0 = D^\chi + I^\chi$, and hence limits the renormalization of the CBO coupling $\lambda_\mathrm{CBO}$. So the LCO vertex $\lambda_\mathrm{LCO}$ can become sizable and eventually diverges at low scales, indicating the system's (subsequent) transition into the LCO phase.

Previous diagrammatic studies suggest a mechanism for LCO driven by CBO fluctuations~\cite{tazai2023chargeloop}.
In contrast, our unbiased FRG calculations uncover a fundamentally different mechanism:
Instead of bond-order fluctuations indirectly driving the LCO via the exchange diagram~\cite{tazai2023chargeloop}, the coincidence of large CBO and LCO terms is due to a shared origin.
In \cref{app:mechanism} we further quantify this mechanism by comparing cross-channel contributions to both CBO and LCO in detail.
Briefly, the initial seed for both LCO and CBO terms comes from the crossed particle-hole channel.
Via an analysis of the quasiparticle bands in this channel, the relevant terms can be demonstrated to be the aforementioned nearest-neighbor spin-exchange processes.
We note the similarity of the mechanism described here and the one found in the parabolic semimetal regime of the Kagome Hubbard model~\cite{baum2026exotic}.
Also there, nearest neighbor antiferromagnetic fluctuations are found to induce LCO.

\begin{figure}
    \centering
    \includegraphics{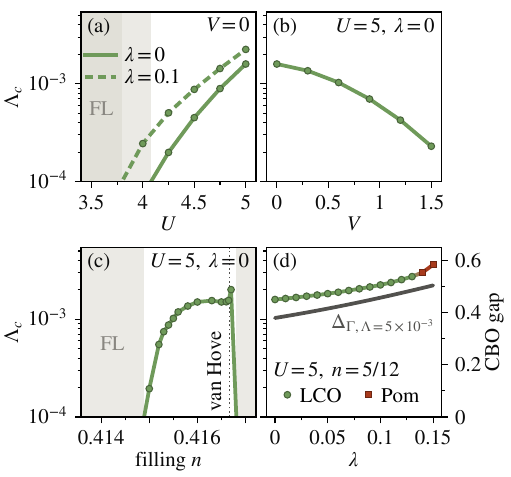}
    \caption{
    Robustness of LCO in the CBO phase.
    (a)~Critical RG scale $\Lambda_c$ as a function of on-site Couloumb interaction $U$ for two electron--phonon coupling strengths $\lambda \in \{0, 0.1\}$. LCO is the leading instability over the whole range $3.5\le U \le 5.0\,t$, diverging once $U\gtrsim 4.0\,t$. Below that the system remains a Fermi liquid (FL) with the CBO background.
    The dependence of $\Lambda_c$ on nearest-neighbor Coulomb repulsion $V$ and filling $n$ is shown in panels~(b,c).
    (d)~Critical scale versus dimensionless electron--phonon coupling $\lambda$.
    We also show the increase of the CBO gap $\Delta_{\Gamma,\Lambda}$ at a fixed scale $\Lambda = 5 \times 10^{-3}$ as a function of EPC strength $\lambda$.
    For $\lambda\gtrsim0.12$ a $d$-wave Pomeranchuk instability replaces LCO.
    For details on the dimensionless EPC parameter $\lambda$ see \cref{app:epfrg}.
    }
    \label{fig:robustness}
\end{figure}

\Cref{fig:robustness} substantiates above results by showing the robustness of the LCO with respect to change in $U$~(a), nonzero nearest neighbor repulsion $V$~(b), doping~(c), and electron--phonon coupling~(d).
In general, a stronger on-site Coulomb interaction increases the critical scale
as expected from the previously discussed spin-fluctuation mechanism.
For strongly increased $U$, the enhanced renormalization of the self-energy leads to a drift of the VHS from the supercell zone center $\Gamma$ to incommensurate values, and thus to slightly incommensurate LCO.
Nearest-neighbor interaction effectively screens the on-site Coulomb repulsion~\cite{profe2024kagome}, resulting in decreased tendency for loop currents.
Still, the LCO is robust even when a sizable Coulomb tail is included in the calculations.
Similarly, doping the system away from Van Hove filling decreases the critical scale as the density of states on the Fermi surface decreases. Crucially, none of the above leads to any other order being favored over LCO.

Lastly, we include dispersive SSH phonons~\cite{baum2026electron}, which directly drive CBO fluctuations, in the calculation.
The phononic and EPC part of the Hamiltonian may be written as
\begin{align}
    \label{eq:phonons}
    H_\mathrm{ph}&=\sum_{\nu,\bv q}\omega_{\nu,\bv q}
    \Big(a^\dagger_{\nu,\bv q}a^{\vdagger}_{\nu,\bv q}+\frac12\Big)\,,\\
    \label{eq:EPC}
    H_\mathrm{el\text{-}ph}&=\frac{1}{\sqrt N}\sum_{\langle i,j\rangle}\sum_{\nu,\bv q}
    g^{(\nu)}_{\bv q,ij}\,\big(a^{\vdagger}_{\nu,\bv q}+a^\dagger_{\nu,-\bv q}\big)\,\Delta_{ij}\,,
\end{align}
where $a^{\vdagger}_{\nu,\bv q}$ are the phonon fields of mode $(\nu,\bv q)$ and frequency $\omega_{\nu,\bv q}$ and $g^{(\nu)}_{\bv q,ij}$ is the EPC, which can directly be expressed via the charge bond operator $\Delta_{ij}$.
The dispersion is derived from a spring model for site displacement fields and the EPC from the hopping perturbations due to the stretching and compression of bonds via the phonons.
A detailed derivation is found in \cref{app:epfrg}.
We find that an increase of EPC (parametrized through the dimensionless parameter $\lambda$, see \cref{app:epfrg} for details) is associated with concomitant increase of CBO gap, while the critical scale of the LCO is only mildly enhanced.
In fact, at larger $\lambda$, a $d$-wave Pomeranchuk instability replaces LCO~\cite{grandi2023theory, cichutek2022phonon, bigi2025pomeranchuk}.
Experimentally, the CDW shows no acoustic phonon softening~\cite{li2021observation}, but it does induce distinct lattice excitations~\cite{oh2026distinct}, pointing towards a cooperative electron- and phonon-mechanism.
Upon decreasing $U$ but keeping the SSH phonons the LCO instability also disappears and the CBO Fermi liquid (FL) is stable down to the energy scales considered in the RG flow, cf.~\cref{fig:robustness}~(a).
Thus phonons do not drive the LCO in the present model, they only enhance the CBO tendencies.

The LCO phase in the SD background obtained here leads to a gap opening at its ordering vector $\bv{q} \sim \mathrm{M}$, i.e., (nearly) commensurate with the $2\times 2$ cell of the CBO. In the commensurate case, where $\bv q=\mathrm{M}$, we show that the onset of LCO order results in a nonzero Chern number $\mathcal C=\pm 1$ of the occupied bands, associated with an anomalous Hall signature (cf.\ Ref.~\cite{haldane1988model}, \cref{app:topology}).
The sign of $\mathcal C$ depends on the chirality of the LCO configuration, such that in layered systems the net in-plane Chern number $\mathcal C = \sum_l \mathcal C_l$ depends on the stacking of the chiralities.
A layer-odd LCO ($q_z = \pi$) in a uniform SD background would then have vanishing in-plane anomalous Hall response. 
According to the GL analysis, such a flux order can be induced even in a layer-even $\bv q=\mathrm{M}$ CBO: The $\gamma$-term in \cref{eq:Ginzburg_Landau} is symmetry-allowed for $\bv q_{1,2,3} = \{\mathrm{M, L, L}\}$.
In an ISD configuration, in turn, the same LCO state opens a topologically trivial gap, see \cref{app:topology}.
Hence the overall Hall response in a three-dimensional system is highly dependent on (i)~the CDW background and (ii)~the layer character of the LCO.

\prlparagraph{Conclusions}%
Our FRG simulations unambiguously identify LCO as secondary instability of the Kagome Hubbard model when starting from a CDW parent state.
The LCO is robust against various perturbations, e.g., long-range interactions, doping, and electron--phonon coupling.
Unlike previous proposals, the LCO is neither generated by CDW fluctuations~\cite{tazai2023chargeloop}, the corresponding SSH phonons, nor by long-range Coulomb repulsion as in the spinless case~\cite{zhan2026loop}.
Instead, antiferromagnetic exchange picked up at intermediate energy scales serves as unified ``glue''{} of CDW and LCO.
This mechanism is reminiscent of what was recently found in the parabolic semimetallic case at 2/3 filling~\cite{baum2026exotic}.

Notably, our results establish that the single-orbital Kagome Hubbard model close to p-type Van Hove filling supports the picture of LCO-induced TRSB below $T_\mathrm{CDW}$~\cite{guo2022switchable, guo2024correlated, mielke2022timereversala, kataria2026evolving}.
We highlight that this model does not account for TRSB through loop currents above $T_\mathrm{CDW}$~\cite{asaba2024evidence, suetsugu2026microscopic, cha2026evidence}.
Regarding the experimentally observed signatures of TRSB above $T_\mathrm{CDW}$, we therefore raise the question whether these are observations of true long range order or rather indications of strong LCO fluctuations, which may break time-reversal symmetry without long-range LCO~\cite{shi2026vestigial}.
In real materials, though, the single-orbital Kagome Hubbard model is, strictly speaking, not applicable: Multiple Van Hove singularities reside close to the Fermi level, and multiorbital effects could rearrange the hierarchy $T_\mathrm{LCO} < T_\mathrm{CDW}$ found in the single-orbital model.

Given the three-dimensionally stacked nature of the CDW in \ch{AV3Sb5}, it remains to be seen how the two-dimensional state based on the SD configuration found here transfers to experimental observables.
Assuming a uniform LCO across SD and ISD layers would result in a nonzero in-plane Hall response, because our LCO state is a Chern insulator only in the SD background.
Further modulation of the LCO in the third dimension is possible---this already happens for the CDW parent state---and could flip the picture. We thus suggest thin-film measurements with defined layer number, because these could distill the two-dimensional contribution and yield direct evidence of LCO.

\medskip
\prlparagraph{Acknowledgments}%
We thank M.~Dürrnagel for fruitful discussions.
This research was funded by the Deutsche Forschungsgemeinschaft (DFG, German
Research Foundation) -- Project-ID 258499086 -- SFB 1170; through the
Würzburg-Dresden Cluster of Excellence on Complexity, Topology, and Dynamics in Quantum Materials (ctd.qmat) -- Project-ID 390858490 -- EXC 2147; and through the Research Unit QUAST -- Project-ID 449872909 -- FOR 5249. J.~W.~Tan acknowledges support from the National Quantum Scholarships Scheme (Master) Scholarship of the National Quantum Office Singapore.

\let\oldaddcontentsline\addcontentsline
\renewcommand{\addcontentsline}[3]{}
\bibliography{references.bib}
\let\addcontentsline\oldaddcontentsline

\supplement{Supplemental Material:\\\paperTitle}

\tableofcontents

\section{Model and parameters}

\begin{figure}
    \centering
    \includegraphics{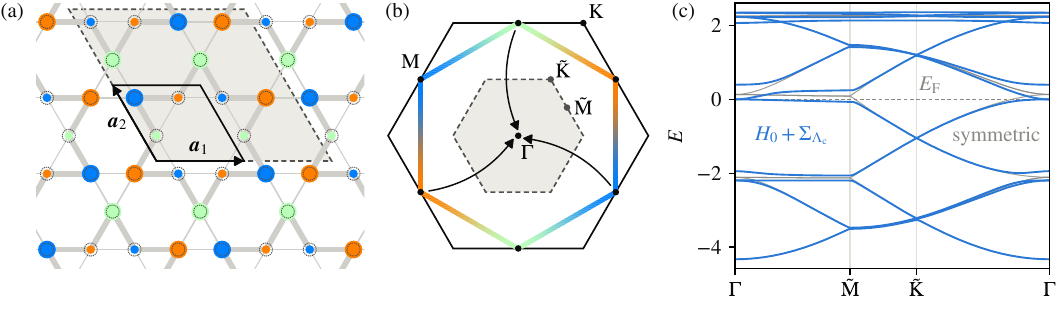}
    \caption{
    Kagome model in the CBO background.
    Panel~(a) shows the real-space Kagome lattice with the CBO order indicated as site and bond modulations.
    The original Kagome unit cell and lattice vectors $\bv a_1$ and $\bv a_2$ are shown, along the extended $2\times 2$ unit cell (gray, dashed rims).
    In panel~(b) we show the Brillouin zone of the symmetric Kagome model, along with its folded counterpart (gray, dashed rims).
    The Fermi surface at the p-type VHS is indicated with its sublattice character.
    Panel~(c) displays the electronic bandstructure in the CBO background with the self energy calculated from the FRG in \cref{fig:flow_and_exchange}~(a).
    We indicate the original bandstructure in gray.
    }
    \label{fig:Kagomelattice}
\end{figure}
\label{app:model}

We work with the Kagome lattice, which consists of corner sharing triangles as shown in Fig.~\ref{fig:Kagomelattice}. The three sublattices are given individual colours in panel~(a), and the unit cell and Bravais lattice vectors are indicated. The lattice vectors are given by
\begin{equation}
    \bv{a}_1 = (1,~0)^T\,, \qquad \bv{a}_2 = \left(\frac{\sqrt{3}}{2},~\frac 12\right)^T \,.
\end{equation}
Since we flow into the symmetry-broken CBO phase, we define the corresponding supercell unit vectors as $\bv{\tilde a}_{1} = 2\bv{a}_1$, $\bv{\tilde a}_{2} = 2\bv{a}_{2}$.
This corresponds to folding the Brillouin zone in two, as pictured in \cref{fig:Kagomelattice}~(b). Thus, the original M points are mapped onto the $\Gamma$ point of the folded Brillouin zone.
At the $5/12$ filling, used throughout this work, each inequivalent M point of the Fermi Surface has pure orbital character (one sublattice), justifying the characterization as a \textit{pure} (p-type) VHS.
Nesting between these points via the transfer momentum $\bv q=\mathrm{M}$ thus connects regions of different sublattice character, which is known as sublattice interference.
As a consequence, the on-site Hubbard interaction $U$ enters p-type Van Hove scattering only via off-resonant sublattices and NN bond channels dominate ordering~\cite{kiesel2012sublattice, kiesel2013unconventional}.

In order to flow into the symmetry broken phase, we treat the initial CBO on a mean field level. The formfactors and characterization of this state are discussed in detail by Profe \emph{et al.}~\cite{profe2024kagome}.
For our purposes, the vector on a mean field level enters as a modulation of bond strengths $\delta t_{ij}=\Delta\,f_{ij}$, where $f_{ij}$ corresponds to the normalized formfactor corresponding to the order.
This modulation is shown through the thickness of the bonds and the size of the sites in \cref{fig:Kagomelattice}~(a). Note that here we choose the Star of David (SD) configuration.
The nonzero mean-field strength opens a gap at the M ($\Gamma$) point of the original (folded) Brillouin zone.
This is shown, in blue in \cref{fig:Kagomelattice}~(c), with the original folded bandstructure in gray.

\section{FRG details}
\label{app:frg-details}
The simulations were performed with the open source library divERGe~\cite{profe2024diverge, profe2024codebase} with the truncated-unity (TU) backend~\cite{husemann2009efficient, lichtenstein2017highperformance, profe2022tu2frg}. The conventions follow Ref.~\cite{beyer2022reference}. 

The model was defined on a momentum grid in a primitive zone spanned out by \texttt{nk} = 48 points. To compute the susceptibility, we also introduce a $16\times 16$ refinement. The vertex is compressed using the truncated-unity approximation, which means that the bosonic transfer momentum is defined on aforementioned grid, while the other (fermionic) momenta are transformed to real space. There, they are stored up to a maximal formfactor distance of $1.51$ in units of the \emph{original} lattice vectors; in these units, the nearest neighbor spacing is $0.5$.
For integration of the FRG differential equation, we use divERGe's adaptive Euler integrator (\texttt{diverge\_euler\_t eu = diverge\_euler\_defaults;}) with non-default parameters 
\begin{itemize}[itemsep=-.3em]
    \eulerParam{eu.Lambda}{10}
    \eulerParam{eu.dLambda\_fac}{0.02}
    \eulerParam{eu.dLambda\_fac\_scale}{1.0}
    \eulerParam{eu.consider\_maxvert\_lambda}{3.e2}
    \eulerParam{eu.lambda\_min}{1.e-4}
\end{itemize}
The flow is terminated when the leading eigenvalue exceeds $3\times 10^2$, or when the scale drops below $10^{-4}$.
Whenever the flow has not diverged up until this minimal scale, we denote the phase as a FL phase.
The scale of divergence can be understood as a measure of the phase transition temperature $\Lambda_c\sim T_c$, as more low energy fluctuations are taken into account with decreasing scale.
The leading instability is determined by decomposing the vertex into the physical channels (charge $2V^D-V^C$, magnetic $-V^C$, superconducting $V^P$) at every transfer momentum $\bv q$, taking the overall leading eigenvalue, and inspecting the eigenvector(s) for their form-factor content.

\section{Flow in the symmetry-broken phase}
\label{app:ssb-flow}
To perform the flow into the symmetry broken phase, we use the standard FRG flow equations for the one-particle irreducible vertices~\cite{profe2024diverge}. We truncate the flow of the three-particle terms, keeping only the self-energy and the two-particle interaction.

Since the FRG equations preserve all the symmetries of the initial Hamiltonian, a flow in the symmetry broken phase requires seeding the self-energy with an initial symmetry breaking term.
We seed a small CBO term $\Sigma_{\Lambda_0} = \Delta_{0}\ll1$ on the mean field level with the CBO form factor in the $2\times2$ supercell, which explicitly breaks translation symmetry.

When self energy corrections are small, scattering in the CBO channel causes both the related vertex elements and the self-energy to increase.
Roughly around $\Lambda_\mathrm{int}\sim\Sigma_{\Lambda_\mathrm{int}}$, these corrections are suppressed by a large-enough gap opening up, as the scale decreases and the self energy increases simultaneously.
This causes both the gap and the related vertex elements to converge to a self-consistent value.
A subsequent transition may appear, represented by the divergence of another vertex eigenvalue at $\Lambda_c<\Lambda_\mathrm{int}$. In the main text, we have found this descendant order to always be the LCO, although \textit{a priori} it need not to be.
\begin{figure}
    \centering
    \includegraphics{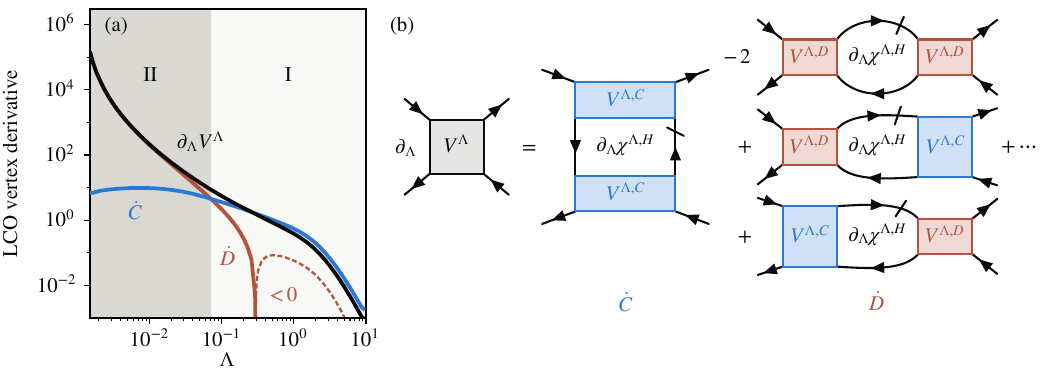}
    \caption{
    Flowing vertex derivatives $\partial_\Lambda\Gamma^\Lambda$ projected on the LCO state.
    Panel~(a) shows the scale-dependent diagrammatic contributions from all diagrams (black), the C-ladder (blue) and the D-channel (red) as defined in panel~(b). 
    The flow of the LCO-projected vertex shows two distinct regimes: Initially (I) its entire growth is driven from the $C$ channel diagram, until eventually for low scales (II) the $D$ channel RPA diagram $D\,\partial_\Lambda\chi\, D$ takes over.
    The data is from the same run as \cref{fig:flow_and_exchange}~(a) ($U=5$).
    }
    \label{fig:partial_flow}
\end{figure}
\section{Scale-resolved mechanism of CBO and LCO}
\label{app:mechanism}
In this section, we elucidate the spin-exchange mechanism already outlined in \cref{fig:flow_and_exchange} in a more explicit manner.
We begin by narrowing down dominant diagrammatic contributions to the FRG.
The diagrams in the flow equation can be split into three classes, denoted by $P$, $C$ and $D$ with three different Mandelstam transfer momenta $\bv s$, $\bv u$, and $\bv t$ respectively:
\begin{align}
    \label{eq:frg-compact}
    \dot V^\Lambda &{}= \dot P^\Lambda + \dot C^\Lambda + \dot D^\Lambda \,, \\
    \label{eq:frg-compact-P}
    \dot P^\Lambda &{}= V^{\Lambda, P} \circ \dot \chi^{\Lambda, P} \circ V^{\Lambda, P} \,, \\
    \label{eq:frg-compact-C}
    \dot C^\Lambda &{}= V^{\Lambda, C} \circ \dot \chi^{\Lambda, H} \circ V^{\Lambda, C} \,, \\
    \label{eq:frg-compact-D}
    \dot D^\Lambda &{}= 
    -2\left( V^{\Lambda, D} - \frac12V^{\Lambda,C} \right) \circ \dot \chi^{\Lambda, H} \circ \left( V^{\Lambda, D} - \frac12V^{\Lambda,C} \right) + \frac12 \dot C^\Lambda \,,
\end{align}
where $V^{\Lambda,X}$ is the full vertex projected onto Mandelstam momentum related to the channel $X$, and $\chi^{\Lambda, P/H}$ refers to the particle-particle (particle-hole) bubble.
The diagrammatic contributions native to one channel thus also renormalize vertex elements related to the other two channels by successive cross-channel insertions (``projections''{}).
To make this explicit, we define the projectors on channel $X$ as $\hat X$, such that $V^{\Lambda, X} = \hat X [V]$.

The physical pairing, magnetic, and charge channels are defined as $V^{\Lambda,\text{pairing}} = V^{\Lambda,P}$, $V^{\Lambda,\text{magnetic}} = -V^{\Lambda,C}$ , and $V^{\Lambda,\text{charge}} = 2V^{\Lambda,D}-V^{\Lambda,C}$.
Both CBO and LCO are native to the charge channel.
Since the latter diverges with an eigenvector of $|\mathrm{LCO}\rangle$, this allows tracking the renormalization of the vertex projected on this state as $\langle \mathrm{LCO} | \partial_\Lambda \Gamma^\Lambda | \mathrm{LCO}\rangle$.
In \cref{fig:partial_flow}~(a), we compare the full scale derivative of this LCO projection (black), along with the two principle diagrammatic contributions $\dot C$ (blue) and $\dot D$ (red).
We see a clear separation of the flow into two regimes I and II: For scales $\Lambda \gtrsim 10^{-1}$ almost all the contributions stem from the C-channel diagrams (I), until the RPA-like bubble in the D-channel leads to a divergence of the LCO at lower scales (II).
This already demonstrates that magnetic exchange coupling, that is native to the crossed particle-hole (C) diagrams, is essential in seeding the LCO.

\begin{figure}
    \centering
    \includegraphics[width=1.0\linewidth]{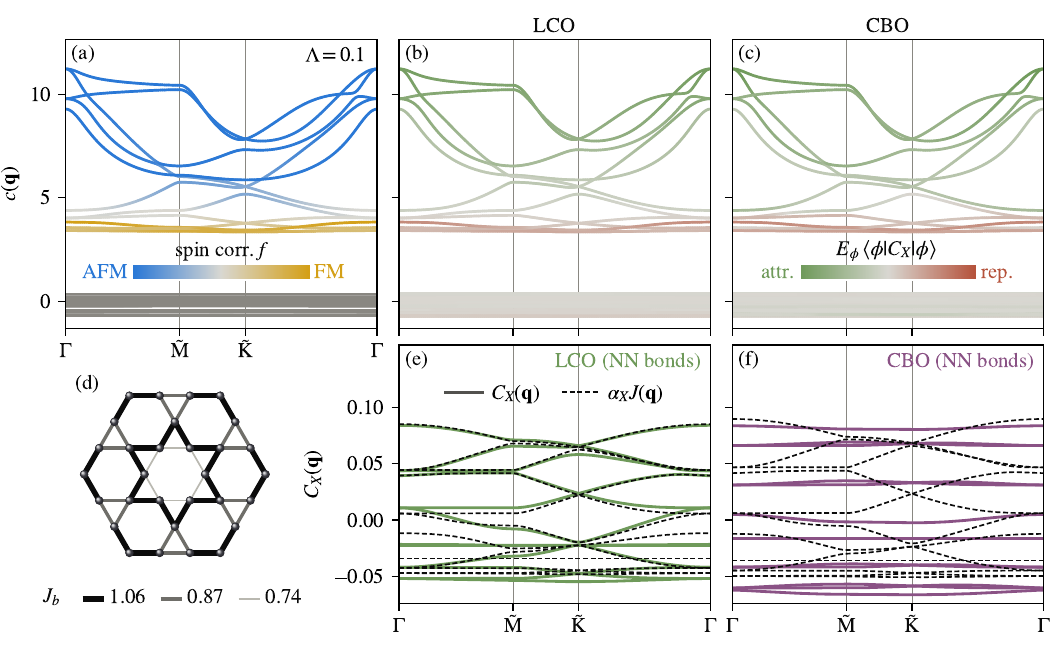}
    \caption{Fluctuation analysis of the effect of spin-exchange on CBO and LCO.
    (a)~We show the $C$-channel quasiparticle bandstructures $c(\bv{q})$ at $\Lambda=0.1$ for the run in \cref{fig:flow_and_exchange}~(a).
    The color indicates nearest-neighbor spin-correlation $f = \frac{1}{4}\langle \phi | A(\bv{q}) | \phi \rangle$ where the adjacency matrix $A(\bv q)$ acts on the on-site components of the quasiparticle state $\phi$.
    The states drawn in gray have bond character and thus cannot be assigned to either AFM or FM.
    Panels~(b,c) display the contribution $E_\phi\langle \phi|C_X|\phi\rangle$ of each state to the LCO and CBO, where $E_\phi$ is the quasiparticle state's eigenvalue.
    Panel~(d) shows the real-space structure of the spin-exchange $J_b$ for three inequivalent types of nearest-neighbor bonds in the star-of-David CBO.
    In panels~(e,f) we plot the C-channel projector $C_X$ on the nearest-neighbor bond components of LCO and CBO (solid), compared to the rescaled nearest-neighbor exchange $\alpha_X J(\bv q)$ (dashed) according to \cref{eq:J_LCO_CBO_correlator}.
    }
    \label{fig:quasiparticle_bandstructures}
\end{figure}

In order to more precisely show the kind of coupling that is responsible for this seeding, we plot the eigenvalues of $V^{\Lambda, C}$ at the intermediate scale $\Lambda = 10^{-1}$ in \cref{fig:quasiparticle_bandstructures}~(a--c).
The dominant states may be classified as being nearest-neighbor antiferromagnetic (AFM), with ferromagnetic (FM) exchange being subleading and all other eigenvalues almost entirely suppressed, see panel~(a).
We further project the outer product of LCO/CBO into the C-channel $C_X = \hat C[|X\rangle\langle X|]$ to calculate the effective attraction of the different quasiparticle states~(b,c), as done for superconducting glue in Ref.~\cite{klebl2026exchange}.
We find that while AFM states are attractive for both LCO and CBO, FM are repulsive, and bond-like states essentially do not matter.

\Cref{eq:J_rewriting,eq:projector_separation_1,eq:projector_separation_2} of the main text already demonstrate how nearest-neighbor interaction can be rewritten to either CBO or LCO bilinears.
In the FRG flow, the broken translation symmetry by the CBO self-energy lifts the degeneracy between different nearest-neighbor exchange terms $J_b$ where $b$ labels different bonds, cf.~\cref{fig:quasiparticle_bandstructures}~(d).

We explicitly define the correlator of bond nearest-neighbor bond components of LCO/CBO with this spin exchange coupling as
\begin{equation}
    \label{eq:J_LCO_CBO_correlator}
    \alpha_X = \frac{\Tr{C_X(\bv{q})J(\bv q))}}{\Tr{|J(\bv q)|^2}} \,,
\end{equation}
where $J(\bv q)$ is just the Fourier transform of $J_b$.
In \cref{fig:quasiparticle_bandstructures}~(e,f), we compare the quasiparticle bandstructures of $C_X$ with those of $J(\bv q)$ rescaled by this factor; and find especially good agreement for the LCO state.
In other words, this means that the nearest-neighbor spin exchange at this intermediate scale is nearly equivalent with the bond-part of the LCO that eventually diverges at lower scales.
The difference between bond-part and the full LCO is only due to mixing terms, that are successively generated at low energy scales.
This is entirely in line with \cref{fig:flow_and_exchange}~(b) where we track the flow of the bond part of LCO and CBO and the charge-channel projection of $J$, namely $\lambda_{J} = -\frac{3}{2} J$, and find good agreement for all scales $\Lambda \gtrsim 10^{-1}$.

\section{Electron--phonon FRG}
\label{app:epfrg}
\begin{figure}
    \centering
    \includegraphics{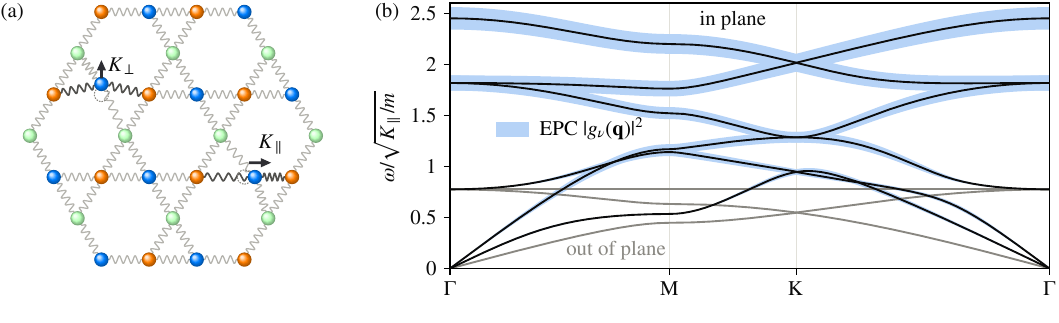}
    \caption{The lattice spring model~(a) and Kagome phonon band structure~(b).
    We indicate the definition of the spring constants in panel~(a), their ratio is $K_\perp/K_\parallel= 0.1$.
    }
    \label{fig:phonons}
\end{figure}

In this section we explain what kind of electron-phonon coupling (EPC) is used for \cref{fig:robustness} and briefly outline how the EPC and the corresponding phonons are included in the FRG.

We work with site phonons that describe the perturbations of the position of the nuclei which make up the Kagome lattice.
To good approximation, these are described by a network of (harmonic) springs [\cref{fig:phonons}~(a)] with longitudinal, transverse, and out-of-plane spring constants $K_\parallel$, $K_\perp$ and $K_z$.
For simplicity we set $K_\parallel = 10 K_\perp = 10 K_z = 10^{-4}\, |t|$ throughout and set the ion mass $m$ to one.
The lattice deformation energy is then given by
\begin{equation}
    E = \frac12\sum_{\langle i,j\rangle}\Big\{
        K_\parallel\big[\vu e_{ij}\cdot(\bv u_j-\bv u_i)\big]^2
      + K_\perp\big|(1-\vu e_{ij}\vu e_{ij}^T)(\bv u_j-\bv u_i)\big|^2\Big\}\,,
\end{equation}
where $\bv u_i$ is the displacement of the nucleus at site $i$ and $\vu e_{ij}$ the unit vector along the bond $(i,j)$.
By diagonalizing this energy functional in momentum space, we obtain the frequencies $\omega^2(\nu, \bv q)$ and polarizations $\bv \epsilon_{\nu,i}(\bv q)$ of the modes $\nu$.
In second quantization the resulting Hamiltonian reads
\begin{equation}
    H_\mathrm{ph}=\sum_{\nu,\bv q}\omega_{\nu,\bv q}
    \Big(a^\dagger_{\nu,\bv q}a^{\vdagger}_{\nu,\bv q}+\frac12\Big)\,,
\end{equation}
where $a_{\nu,\bv q}$ is the bosonic phonon operator.
To linear order in the deformation $\bv u$, the stretching/compression of a bond reduces/increases its hopping $t\to t-\alpha t\,\vu e_{ij}\cdot(\bv u_j-\bv u_i)$, inducing the EPC term
\begin{equation}
    H_\mathrm{el\text{-}ph}=\frac{1}{\sqrt N}\sum_{\langle i,j\rangle,s}\sum_{\nu,\bv q}
    g^{(\nu)}_{\bv q,ij}\,\big(a^{\vdagger}_{\nu,\bv q}+a^\dagger_{\nu,-\bv q}\big)
    \big(c^\dagger_{is}c^{\vdagger}_{js}+\mathrm{h.c.}\big) \,,
    \label{eq:H_elph}
\end{equation}
with an EPC $g^{(\nu)}_{\bv{q}, ij}\propto\alpha$ of the phonon mode $(\nu,\bv q)$ with the hopping on the bond $(i,j)$ and spin index $s\in \{\uparrow,\downarrow\}$.
This coupling can be rewritten explicitly in terms of the nearest-neighbor CBO operators
\begin{equation}
    H_\mathrm{el\text{-}ph}=\frac{1}{\sqrt N}\sum_{\langle i,j\rangle}\sum_{\nu,\bv q}
    g^{(\nu)}_{\bv q,ij}\,\big(a^{\vdagger}_{\nu,\bv q}+a^\dagger_{\nu,-\bv q}\big)\,\Delta_{ij}\,,
    \label{eq:H_elph_CBO_app}
\end{equation}
with $\Delta_{ij}=\sum_s\big(b_{ijs}+b_{jis}\big)$, $b_{ijs} = c^\dagger_{js}c^{\vdagger}_{is}$ as in the main text.
In \cref{fig:phonons}~(b) we plot the phonon bandstructure overlayed with the quadratic EPC strength of each mode (blue).
Since the out-of-plane modes do not modulate in-plane bond distances (to first order), their induced EPC vanishes.
Based on the maximum electron-phonon coupling (top branch at $\bv q = \Gamma$), we define the dimensionless electron phonon coupling strength
\begin{equation}
    \lambda=\max_{\nu,\bv q}\frac{|g_\nu(\bv q)|^2}{W\omega_{\nu,\bv q}}
    \label{eq:EPC_lambda}
\end{equation}
where $W = 6$ is the electronic bandwidth.
The maximum in \cref{eq:EPC_lambda} lies in the uppermost $\bv q=\Gamma$ branch. We only tune $\lambda$ via rescaling of the coupling while keeping the phonon bands fixed.

The EPC is included in the FRG calculations in the usual EPFRG manner~\cite{baum2026electron}, following Refs.~\cite{honerkamp2007phonons, wang2015phonon, yang2022functional, aleryani2025intertwined}.
Briefly, as the full Hamiltonian is quadratic in the phononic fields, one may integrate out these fields exactly, obtaining a retarded interaction $V^{\mathrm{R},\Lambda}$.
Already on the bare level, i.e., without renormalization corrections, this retarded interaction's contribution in the flow equations is explicitly dependent on the flow scale.
The crucial approximation is then to neglect all further scale dependencies of the retarded vertex itself $V^{\mathrm{R},\Lambda} \approx V^{\mathrm{R},\Lambda_0}$ and to only let the static part of the interaction $V^{\mathrm{S},\Lambda}$ flow.
We justify this by the fact that the dominant symmetry-breaking terms remain static.
The influence of the retarded vertex is therefore in its effect on the renormalization of the static vertex, and all further contributions are neglected.

Without electron--electron interactions, the $D$-channel diagrams of the EPFRG are exactly equivalent to the lowest-order renormalization of the phonon frequency via the particle-hole bubble.
In that picture, a softening of a phonon mode to $\omega^2_{\nu,\bv q} = 0$, becomes equivalent to a divergence CBO eigenvalue via the $D$-channel bubble diagram.

The primary result of the EPC is an increase in CBO tendencies, as indicated by the enhancement of the gap in \cref{fig:robustness}~(d).
Though the critical FRG scale is mildly enhanced by an increase in $\lambda$, we find a transition away from LCO towards a predominantly bond-like $E_2$ ($d$-wave) Pomeranchuk instability at higher values. This Pomeranchuk instability is an orthogonal linear combination of the remaining M-point CBO states that are not condensed in the (I)SD configuration, i.e., it is rooted in the same fluctuations as the CBO itself.

\section{Topology}
\label{app:topology}
\begin{figure}
	\includegraphics{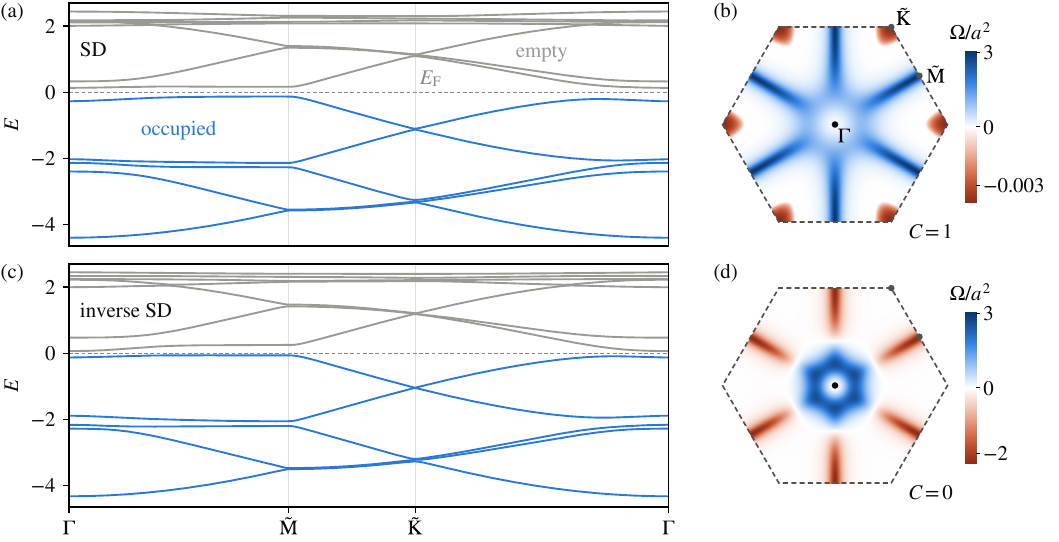}
	\caption{Interacting mean field bandstructure of the $3\bv{q}$ LCO state.
    (a) shows the bandstructure of LCO and star-of-David CBO with occupied states highlighted in blue.
    The Berry curvature from the occupied bands is shown in (b) and gives a Chern number of $C=1$.
    The state shown here corresponds to the LCO eigenvector of \cref{fig:flow_and_exchange}~(a) with the CBO background corresponding to the same run's self-consistent self-energy result.
    We compare with the bandstructure in inverse star-of-David background (c) and Berry curvature (d).
    Even though the bandstructure also has a nonzero gap, the Chern number vanished in that case.
    }
	\label{fig:berrycurvature}
\end{figure}

We conclude with a discussion of topological signatures of the $3\bv q$ LCO in the SD CBO background obtained from the FRG.
By reversing the CBO gap, we additionally compare with the inverse SD background.
The mean field bandstructure in the LCO state in both cases is shown in \cref{fig:berrycurvature}~(a,c).
In both the SD and ISD cases, the LCO opens a gap at the Fermi level separating the occupied from the empty bands.
In \cref{fig:berrycurvature}~(b,d) we show the Berry curvature $\Omega(\bv k)$ of the occupied bands in position gauge.
In the SD case~(b) the integral, i.e., the Chern number $\mathcal C = \frac{1}{2\pi}\int_\mathrm{BZ}\dd^2k\,\Omega(\bv k)$, has a nonzero value $C = \pm 1$, depending on the sign of the LCO.
In the inverse SD background~(d), the Chern number vanishes.

\suppbibliography

\end{document}